\pdfoutput=1
\documentclass[11pt,a4paper]{article}

\usepackage[T1]{fontenc}
\usepackage[margin=25mm]{geometry}
\usepackage[round,authoryear]{natbib}
\usepackage{graphicx,amsmath,amssymb,amsthm,booktabs,longtable,array}
\usepackage{xcolor,textcomp,listings,placeins,needspace}

\providecommand{\pkg}[1]{\textbf{#1}}

\providecommand{\code}[1]{\texttt{#1}}
\newcommand{\longanontitle}{longanon: Statistical Analysis of Disclosure-Controlled Longitudinal Data Releases in R}
\usepackage[hidelinks]{hyperref}
\theoremstyle{plain}

\hypersetup{bookmarksdepth=2,pdftitle={\longanontitle},pdfauthor={Murat Sariyar and Marko Miletic}}
\lstdefinestyle{Rcode}{language=R,basicstyle=\small\ttfamily,
  keywordstyle=\mdseries,columns=fullflexible,keepspaces=true,showstringspaces=false,
  breaklines=true,breakatwhitespace=true,upquote=true}
\lstnewenvironment{CodeInput}{\lstset{style=Rcode,frame=single,
  framerule=.35pt,framesep=5pt,rulecolor=\color{black!35},backgroundcolor=\color{black!3}}}{}
\lstnewenvironment{CodeOutput}{\lstset{style=Rcode,language={},frame=l}}{}

\title{\longanontitle}
\author{Murat Sariyar\thanks{Correspondence: \href{mailto:murat.sariyar@bfh.ch}{murat.sariyar@bfh.ch}} \and Marko Miletic}
\date{}
\begin{document}
\maketitle
\begin{center}
School of Engineering and Computer Science\\
Bern University of Applied Sciences, Biel/Bienne, Switzerland\\[4pt]
\small ORCID: \href{https://orcid.org/0000-0003-3432-2860}{0000-0003-3432-2860} (Sariyar),
\href{https://orcid.org/0009-0006-4208-6780}{0009-0006-4208-6780} (Miletic)
\end{center}

\begin{abstract}
Coarsening dates in a longitudinal data release can reduce the information
available for matching records while also changing which analyses the
file supports. The R package \pkg{longanon} constructs candidate releases,
counts compatible histories under specified matching assumptions, and
computes statistics or bounds from the resulting files. We study how
grouping features, retained fields and timing precision affect these
two outcomes. In 948 retail account histories, thirty-day intervals
determine six of eight timing and order statistics withheld from
construction. A probe using two known timed events gives no unique matches
among 785 eligible accounts. Adding the exact invoice count gives 46.
In simulated activity histories, we ask whether more than 55\% of units
have at least three time units of overlap between two activities in a fixed
window. Grouping on overlap, lag and endpoints establishes this in 15 of
16 cohorts with switching timing regimes. Grouping on endpoints establishes
it in 10. With continuously varying timing, the corresponding counts are one
and zero. Both groupings meet the same audited limits, while candidate sets
still differ across units. These examples show how to choose released fields
for a specific analysis and check what those fields disclose under the
matching assumptions.
\end{abstract}


\section{Introduction}
\label{sec:intro}

A retailer wants to share account histories so that analysts can study repeat
purchases. Exact dates help answer the question and may also help someone
recognise an account. Suppose the retailer keeps every purchase and reports
its time in thirty-day intervals. The analyst can count accounts with at
least two purchases before day 90, an interval boundary. Day 45 lies
inside an interval, so the released dates may only bound the corresponding
fraction. The same coarsening can therefore work for one question and leave
another unresolved.

\begin{figure}[!htbp]
\centering
\includegraphics[width=\linewidth]{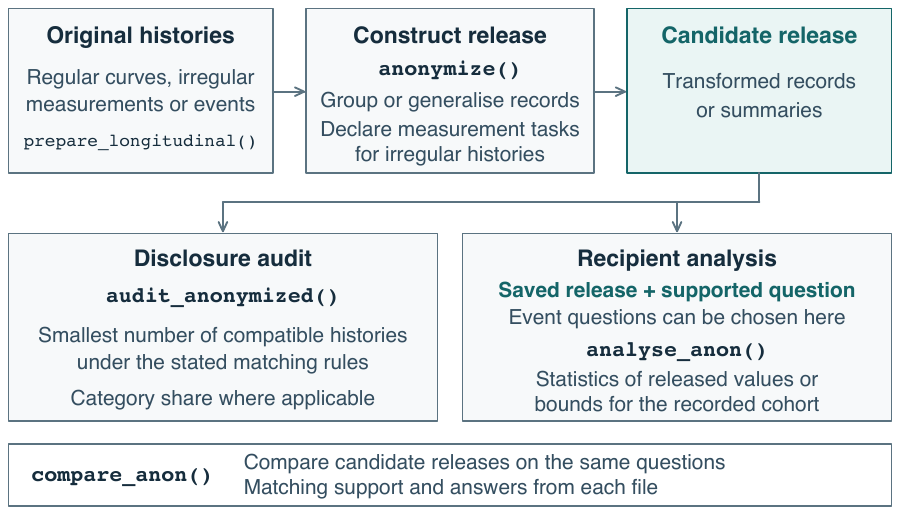}
\caption{The producer constructs and audits a candidate release. The
recipient can ask supported event questions after receiving it. For
irregular measurements, the producer declares which statistics to
summarise, and the recipient can later choose cutoffs for those statistics.}
\label{fig:package-structure}
\end{figure}

The R package \pkg{longanon} constructs candidate releases and checks both
the scope for matching records and the information available for analysis.
The producer states which facts a matcher might know and compares files
using the same question, clock and denominator. From the saved file, a
recipient can compute a statistic of the released values or bound a
statistic for the original cohort. The recipient runs supported queries
in a separate R session (Figure~\ref{fig:package-structure}). We use retail
histories, repeated measurements, recorded activities and simulations to
examine which choices about grouping and published fields matter for those
questions.

For aligned curves, MDAV microaggregation in \pkg{sdcMicro} can group the
observed vectors \citep{templ2015}. Reusing its groups lets us isolate what
changes when the published summaries change. For event histories, PRETSA
protects prefixes and annotations \citep{pretsa2023}. We compare interval
releases with TLKC in \pkg{PC4PM}, where suppression changes the available
histories and can change the roster \citep{rafiei2020,pc4pm2021}.

\citet{amiri2025} generalise longitudinal sequences under
constraints for a matcher who knows a subsequence of identifying values.
To decide whether to use a generalised file for a specific analysis, we
also need to know which values of an intended statistic are consistent with
its fields. This is a partial-identification problem \citep{cattaneo2014lir}.
Our simulated cohorts provide known timing structures for testing these
calculations. Model-based synthesis draws new histories from a fitted model
\citep{flexsynth2026}. For statistics specified in advance, PaPPI illustrates
differentially private publication \citep{kabierski2021}. We examine this
option with OpenDP counts and an explicit privacy budget \citep{near2025}.

\section{Constructing and evaluating a release}
\label{sec:methods}

\subsection{Roster, clock and released fields}

The source roster lists the people, accounts or cases eligible for analysis,
including units with no recorded events. A unit may contribute several
episodes. \code{prepare\_longitudinal()} maps the source columns and
\code{anonymize()} constructs a release with a clock and retention rules.
Those rules tell the recipient which records the file promises to retain.
Table~\ref{tab:release-formats} connects the available fields to the questions
they can support. For example, a duration needs start and end information,
while a change across two measurement windows requires readings in both.

\begin{table}[!htbp]\centering\small
\begin{tabular}{@{}>{\raggedright\arraybackslash}p{.23\linewidth}
  >{\raggedright\arraybackslash}p{.32\linewidth}
  >{\raggedright\arraybackslash}p{.36\linewidth}@{}}
\toprule
Source data & Fields available to the analyst & Result \\
\midrule
Trajectories on one grid & Group mean curves on the recorded grid &
Statistics of the released curves \\
Irregular measurements & Possible cells and counts and extrema for declared tasks &
Bounds for observed means, slopes or changes among eligible units \\
Event histories & Activity, order and permitted times of retained events &
Bounds for pattern fractions over the recorded roster \\
Paired activity intervals & Start and end ranges, with overlap envelopes where available &
Bounds on durations, overlap and recurrence \\
\bottomrule
\end{tabular}
\caption{Source structures and the calculations supported by the associated release formats}
\label{tab:release-formats}
\end{table}

For trajectories observed on a common grid, microaggregation replaces
each member's trajectory by the pointwise mean of its group. Groups can
be formed by Euclidean distance between observed values or by Euclidean
distance between consecutive slopes \citep{nin2006}. On a common grid
\(t_1<\cdots<t_m\), the slope in coordinate \(j\) is
\((x_{i,j+1}-x_{i,j})/(t_{j+1}-t_j)\) for unit \(i\). The choice of
distance changes which curves are grouped, while the released values
are still means on the original grid. The \pkg{sdcMicro} adapter uses
its implementation of maximum distance to average vector (MDAV)
microaggregation \citep{templ2015}.

For irregular measurements, the producer specifies a quantity such as
the change in mean between two windows. The release can carry ranges
for that quantity and counts and extrema of the values among eligible
units.
For timed events, the interval construction reports an activity, its
position in the retained sequence and its time cell on a declared clock.
The partition can be fixed before construction or selected by the
producer. A retention rule states which occurrences the file keeps.
For paired activities, the release can also include the range of
overlap within an episode. Appending an overlap range changes the
published fields and therefore the signature used in the audit.

\subsection{Auditing compatible histories}

To see what a matcher can learn, consider someone who knows when a purchase
occurred. A history is a candidate if it contains a purchase whose published
interval covers that time. Two known events must also fit the published
order. The number of compatible accounts is the support for those facts.
This uses the candidate-set idea of TLKC for event logs \citep{rafiei2020}
with compatibility defined by the published intervals and order.
The audit checks whether the smallest support meets \(k\) and, if requested,
whether the share of any sensitive category in a candidate set stays at or
below \(C\). For paired intervals the audit uses classes with identical
published signatures, including endpoint and overlap ranges and structural
fields.

Support counts describe which records fit the stated facts. Estimating
re-identification probabilities also requires assumptions about what a
matcher knows and how they choose among candidates. The producer separately
verifies that the published ranges contain the source values and that the
file keeps every record promised to the recipient (Appendix~\ref{sec:contracts}).

\subsection{Bounds for recorded outcomes}

For an event query, each account either has a match in its original history
or contributes zero. The reader counts an account in the lower bound if it
finds a retained sequence that satisfies the query for every allowed
assignment of its times. It excludes an account from the upper bound if
the ranges and retention rules rule out a match. Any source match must
still fit the subsequence of labels retained in full. Averaging the two
indicators over the roster gives bounds on the recorded fraction. Coincident
bounds determine that fraction.

A gap between the bounds can arise from coarsening or from the reader's
search. Consider three ordered purchases in \([0,2)\). Their two adjacent
gaps sum to less than two, so at least one pair must be at most one time unit
apart. At times \((0,1.5,1.5)\) only the second pair qualifies. At
\((0,0,1.5)\) only the first qualifies. The reader looks for a single pair
that meets the condition throughout the allowed times, so it returns
\([0,1]\) even though the answer is one. Across 60 small configurations,
the exact calculation in the appendix
(Section~\ref{supp:event-reader}) and the reader resolve 36. Of the other
24, four can be resolved from the saved cells by the exact calculation.

For activities with start and end times, the endpoint ranges bound overlap
in a query window. A saved range \([\ell,u]\) for total overlap in an episode
can sharpen that result. If the episode's enclosing span lasts \(v\) inside
the query window and \(o\) outside, at least \(\max(0,\ell-o)\) and at most
\(\min(u,v)\) of the overlap can fall inside the window. The reader intersects
these bounds with those from the endpoints and combines the episode results
to bound total overlap or recurrence. These statements concern recorded
histories. Generalising to a population requires assumptions about how
units and observations entered the data.

\section{Retail account histories}
\label{main:customer-results}

We follow 948 accounts in the UCI Online Retail data whose first eligible
invoice occurs in December 2010 \citep{chen2015}. Each account's clock
starts at its first recorded event. The 300-day window contains 8,061
purchase or cancellation events, one per invoice. Each account contributes
once to a fraction and may represent several people.

\begin{figure}[t]\centering\includegraphics[width=\linewidth]{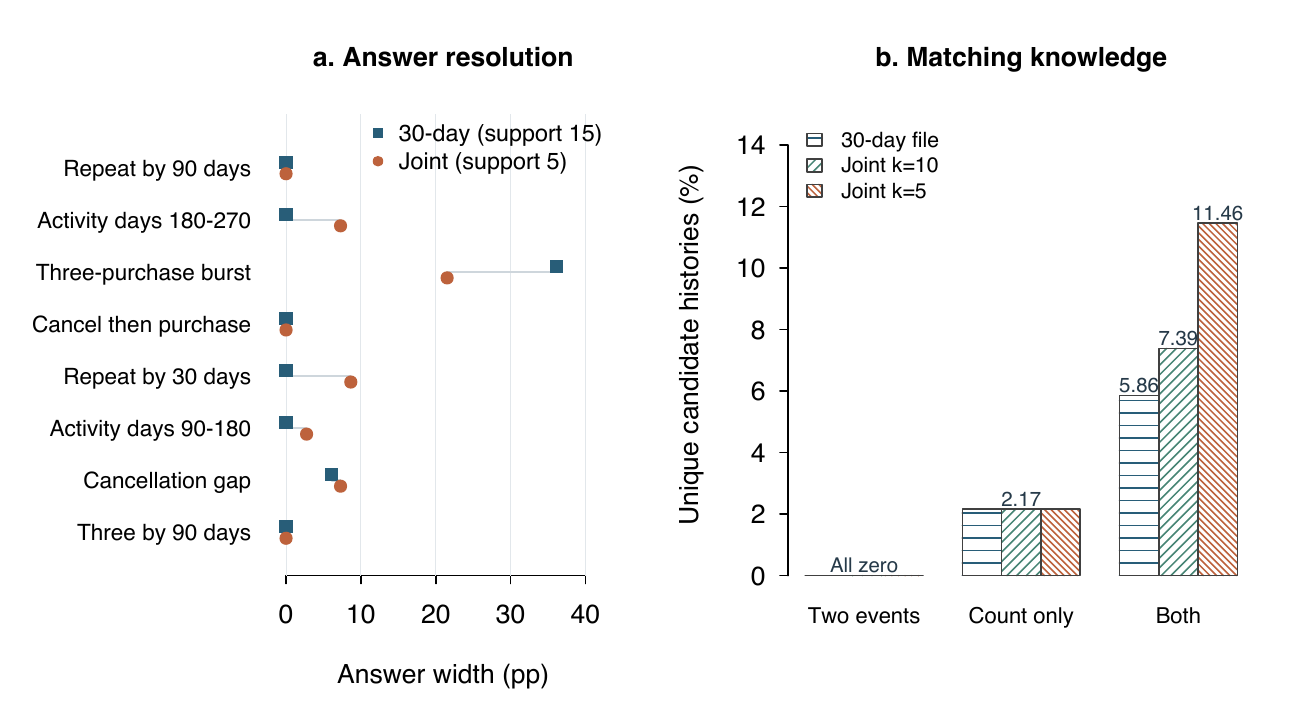}
\caption{Answer bounds and matching in the retail study.
(a) Certified interval widths for each question on 948 accounts,
in percentage points. Six widths for the thirty-day file are zero.
The two partitions are nonnested and have different minimum
supports. (b) Unique matches among 785 accounts when the matcher
knows two timed events, the exact invoice count, or both.
All three files retain every invoice, so the count alone gives
the same number of unique matches in each file}\label{fig:main-customer}\end{figure}

The thirty-day file retains every invoice and its order. It determines
that 56.01\% of accounts made at least two purchases before day~90 and
45.46\% made a purchase after a cancellation. It answers six of the eight
questions withheld from construction, including three from the extension
of the original question set. Day~45 falls within an interval, so the
repeat-purchase share is bounded by \([32.59,48.52]\%\), which encloses
the recorded 43.35\%. An adapted grid narrows the bounds for three purchases
separated by gaps of at most fourteen days from \([0,36.08]\%\) to
\([9.92,31.43]\%\). The same change takes the minimum support from 15 to
five and widens the bounds for some window queries
(Figure~\ref{fig:main-customer}).

Retaining every invoice preserves the exact count, which may help a matcher
who already knows it. For the 785 accounts with at least two invoices, we
supply the types, order and elapsed days of the first and last events. In
the thirty-day file these facts yield no unique matches. The exact count
alone yields 17 unique matches, and the count together with the timed
events yields 46. The reported minimum support of 15 covers the timed
events. A matcher who also knows the count can discard otherwise compatible
accounts (Appendix~\ref{sec:knowledge-results}).

\subsection{Suppression with PC4PM}

Suppression changes the history an analyst sees and can also change the
roster. We run TLKC in \pkg{PC4PM} on the same source histories at day
accuracy with knowledge of up to two events, unrestricted category shares
and \(K=10\) \citep{rafiei2020,pc4pm2021}. Preprocessing excludes 246
accounts. The export ultimately contains 640 accounts and 748 events.
The ninety-day repeat-purchase fraction is 56.01\% in the original cohort
and 47.81\% in the original histories of the accounts that survive.
Computing it on the exported events gives 13.91\%. The first drop comes
from the change of roster. The second comes from the change in those
accounts' histories. The interval file keeps the roster, event order and
the events' position relative to day~90.

We give the same matching probe two events at their original elapsed days.
Before supplying the count, just six true targets fit the \(K=10\) export
and one of these matches is unique and correct. An omitted target, altered
time or removed event can prevent a match. The number of unique correct
matches is therefore interpretable alongside the number of true targets
that the probe can still find. Each release's protection claim applies to
its own clock and matching rules (Appendix~\ref{sec:external-protocol} and Table~\ref{tab:retail-external}).

\subsection{Private answers to a fixed workload}

For fixed questions, \code{release\_temporal\_counts()} publishes noisy
counts through OpenDP. We evaluate sets of four and eight retail queries,
each with a differential privacy budget of \(\epsilon=1\).
The differential privacy guarantee covers replacement of one complete
account history at fixed roster size and public settings \citep{dwork2014}.
A history contributes zero or one to a count, so one replacement changes
each count by at most one. OpenDP checks the integer Laplace mechanism for
each count. The component budgets sum to one within each set. Under the
same replacement model, sequential composition gives a bound of
\(\epsilon=2\) for jointly releasing the two sets of noisy answers from
the same cohort. With a fixed budget per set, allocating it equally to
more counts adds more noise to each answer.

The simultaneous 95\% bands for mechanism error are 4.49 and 9.95
percentage points wide before clipping for four and eight queries. For one
three-purchase query, the recorded four-query run gives
\([18.22,22.71]\%\). The thirty-day file yields the deterministic enclosure
\([0,36.08]\%\) for the original fraction. The noise band concerns repeated
runs of the privacy mechanism, while the enclosure holds for every source
history compatible with the file. Recipients can ask supported new questions
of the interval file. Publishing additional private counts requires
accounting for their privacy cost.

\section{Which features and fields to retain}
\label{sec:temporal-precision}

Activities can have similar start and end times and still overlap very
differently. Here we keep the released fields fixed and ask whether grouping
by temporal features improves overlap bounds. We compare groups based on
endpoints with groups that also use overlap and lag features and redistribute
weight across feature families. Both files use the same rounding, recurrence
strata and category repair. We set the evaluation windows and cutoffs aside
during construction. Each simulated cohort has 960 units, with times
generated either continuously or in distinct regimes (Appendix~\ref{supp:design}).

In the first continuous cohort, the fraction for which A and B overlap for
at least three time units in \([0,30]\) is bounded by \([50.52,90.10]\%\)
with endpoint grouping and by \([56.77,85.94]\%\) with temporal grouping.
The latter lower bound establishes that the fraction exceeds 55\%. The true
fraction also exceeds 55\% in all 32 additional cohorts. Under regime timing,
the temporal file establishes this in 15 of 16 cohorts and the endpoint
file in 10. Under continuous timing the counts are one and zero.

Temporal grouping narrows the mean bounds for ten overlap and recurrence
questions in each new cohort. Mean widths still reach 38.33 percentage
points under continuous timing and 42.71 under regimes
(Table~\ref{tab:main-primary-effects}). In the continuous cohorts, the
temporal file establishes exceedance of 50\% in 11 cohorts and the endpoint
file in none. Both leave the 60\% question open in all 16. Even under the
same continuous law, the bounds for two clock-time and two lag questions
widen on average by 8.69 and 10.73 points respectively (Appendix~\ref{supp:design}).

The smallest signature class has five units and the largest category share
is 0.80 in every cohort under both methods. Within continuous cohorts,
temporal grouping nevertheless gives 12.9\% of units fewer candidates and
15.3\% more, on average. The maximum category share in a unit's candidate
set rises for 26.7\% of units and falls for 25.4\%. The regime cohorts show
changes in both directions as well. Thus the same global extrema can coexist
with different candidate sets and category shares for individual units.

\begin{table}[!htbp]\centering\small
\begin{tabular}{@{}lrrrr@{}}\toprule
Timing model & Cohorts & Endpoint & Temporal & Gain [95\% CI] \\\midrule
Continuous & 4 & 46.69 & 36.59 & 10.10 [7.20, 13.00] \\
           & 16 new & 46.00 & 38.33 & 7.66 [6.57, 8.75] \\
Regime & 4 & 50.10 & 43.00 & 7.10 [6.28, 7.92] \\
       & 16 new & 50.09 & 42.71 & 7.38 [6.43, 8.33] \\
\bottomrule\end{tabular}
\caption{Mean bound widths for ten overlap and recurrence questions.
The gain and paired $t$ interval compare releases from the same
cohorts, in percentage points. New draws evaluate the two previously
studied timing models}
\label{tab:main-primary-effects}\end{table}

\subsection{Decisions near an overlap threshold}

The difference between narrower bounds and a resolved decision is clearest
near a cutoff. We use four draws under each timing law at source fractions
of 45, 54, 55, 56 and 70\%, for 40 cohorts. Both files rule out exceedance
of 55\% in all eight cohorts at 45\% and establish it in all eight at 70\%.
Both leave all eight open at 56\%. At 54 and 55\%, both establish a
fraction of at most 55\% in five and four cohorts respectively.

The extra features also change who has fewer compatible records. In the
same 40 cohorts, selecting the full temporal variant whenever it narrows
the mean width saves 3.57 points on average. Requiring that at most 10\%
of units lose candidates permits six switches and saves 0.47 points averaged
over all 40 cohorts. The analysis that varies overlap and lag features
separately is in the appendix (Section~\ref{supp:decision-design}).

We also construct paired intervals from the Charades activity annotations
\citep{sigurdsson2016charades}. Seventy-one people have two usable clips
with both holding a drinking vessel and drinking. The annotations show at
least five seconds of total overlap in 97.18\% of those people. With a
minimum signature class size of five, endpoint grouping bounds that fraction
at \([63.38,100]\%\), and temporal grouping raises the lower bound to
70.42\%. This comparison concerns the two selected clips per person and
the annotated pair of activities.

\subsection{Counts and extrema for a fixed grouping}

Holding the groups fixed lets us isolate the effect of changing the
published fields. We reuse the same MDAV groups for repeated bilirubin
measurements in \code{pbcseq} \citep{murtaugh1994}. Of the 249 participants
with readings in both windows, 17.3\% have at least a twofold increase
in geometric mean bilirubin. Counting doublings of group means gives
6.4\% because that calculation counts a different event. The means and a
declared range of changes bound the source fraction at \([0.8,88.4]\%\).
Adding counts and extrema narrows it to \([7.6,53.4]\%\). For 25.7\% of
eligible participants the individual change equals a published extremum.
No individual change equals a centroid change. An extremum can narrow a
candidate set when the matcher knows facts connecting its value to a person.

A count of doublings gives 17.3\% exactly and bounds the fraction with a
fourfold increase at \([0,17.3]\%\). The grouped sets narrow this to
\([1.6,11.2]\%\), while histogram bands with powers of two as boundaries
give the exact fraction, 1.6\%. Moving the bands by half a log-base-two
unit improves the threefold bound, puts the fourfold cutoff inside a band
and creates a band with one observation (Table~\ref{tab:pbc-cutoffs}).
Someone who knows a participant falls in that band knows the participant
is alone in it. The counts concern this declared change. Other windows or
subgroups require additional information, and any comparison of protection
across files needs a common matching model (Appendix~\ref{supp:pbc}).

\begin{table}[!htbp]\centering\small
\setlength{\tabcolsep}{3pt}
\begin{tabular}{@{}lrrrrr@{}}\toprule
Increase & Source & Matched sets & Doubling count & Factor-two bands & Shifted bands \\\midrule
Twofold & 17.3 & [7.6, 53.4] & 17.3 & 17.3 & [8.8, 34.5] \\
Threefold & 6.8 & [4.0, 28.1] & [0.0, 17.3] & [1.6, 17.3] & [0.4, 8.8] \\
Fourfold & 1.6 & [1.6, 11.2] & [0.0, 17.3] & 1.6 & [0.4, 8.8] \\
\bottomrule
\end{tabular}
\caption{Percentages reaching each increase among the same 249 eligible participants.
Each output uses one saved file for all three cutoffs}
\label{tab:pbc-cutoffs}
\end{table}

\subsection{Curve levels and rates of change}

For complete curves, replacing each with its group mean preserves the grand
mean at each time and hence its linear summaries, including mean slopes and
changes. Dispersion and threshold counts depend on how the curves are
grouped. We compare Euclidean distance, short time-series distance (STS),
which uses adjacent slopes \citep{nin2006}, and \pkg{sdcMicro} MDAV on 18
cohorts of 128 curves measured at 24 times. The mean slopes and changes agree
with the source to numerical precision. At \(k=8\), paired intervals for
the differences in error between Euclidean grouping and MDAV include zero
for both the standard deviation of change and the fraction of positive
changes.

\begin{figure}[!htbp]\centering
\includegraphics[width=\linewidth]{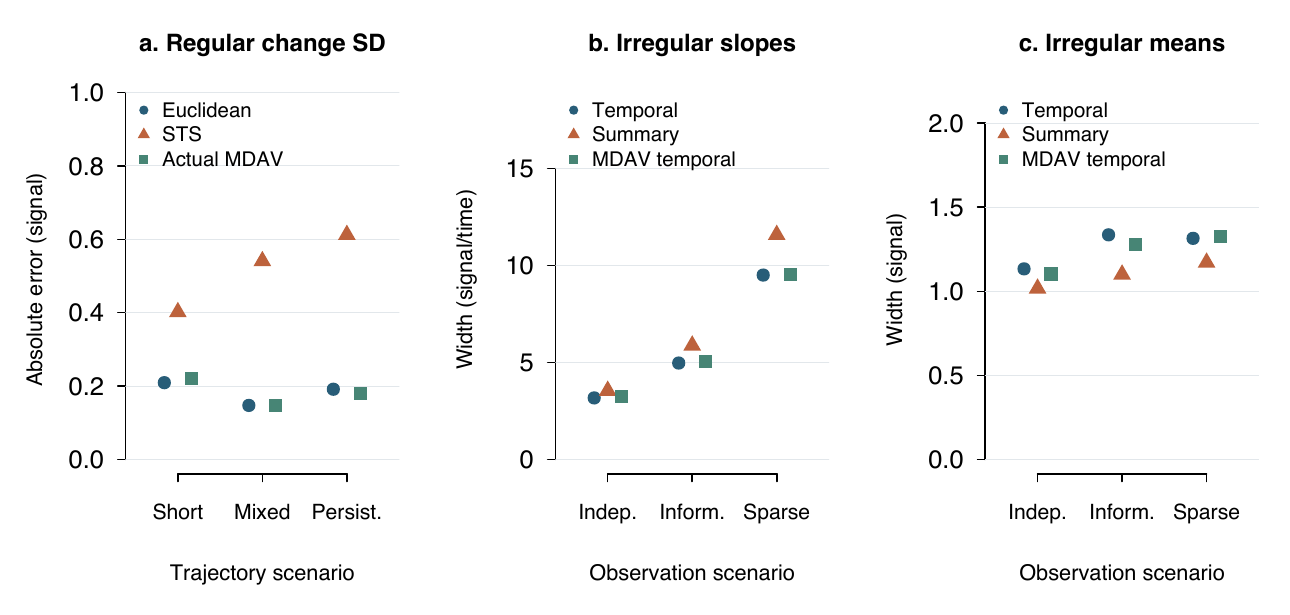}
\caption{Numerical simulations at \(k=8\), averaged over six
128-unit cohorts per scenario. Panel (a) shows error in the standard
deviation of change on regular curves. Panels (b) and (c) show widths
of slope and mean bounds from irregular observations}
\label{fig:main-numeric}
\end{figure}

For irregular measurements, the files put times and values into cells of
widths 0.1 and 0.25. The 18 simulated cohorts share a latent law and differ
in their visit schedules. At \(k=8\), using temporal features in place of
simple summaries narrows the mean slope bounds from 3.548 to 3.174, 5.880
to 4.973 and 11.586 to 9.510 across the three schedules, while the bounds
for means widen (Figure~\ref{fig:main-numeric}). When both algorithms receive
the temporal features, all nine paired intervals include zero. The evidence
supports changing the features for slope questions and leaves the relative
performance of the two algorithms uncertain.

The visit schedule changes the set of units eligible for a change statistic.
Both windows have readings for all 128 units under independent visiting,
99--107 under informative visiting and 51--60 under sparse visiting. The
widths across schedules therefore refer to statistics with different
denominators.

\section{R example}
\label{sec:tutorials}

Suppose a retailer wants to establish that more than half of forty
artificial accounts bought at least twice before day~90. We compare two
files that preserve order, one with thirty-day bands and one with a single
band. We require at least five compatible histories under the timing audit.
The setting \code{confidence = 1} leaves category shares unrestricted.

\Needspace{12\baselineskip}
\begin{CodeInput}
library(longanon)
data("customer_histories", package = "longanon")

grids <- list(days30 = seq(0, 300, 30), one_cell = c(0, 300))
releases <- lapply(grids, function(grid) {
  anonymize(customer_histories, type = "events", breaks = grid,
            k = 5, confidence = 1)
})
audits <- lapply(releases, audit_anonymized)
stopifnot(all(vapply(audits, function(a) a$passed, logical(1))))
\end{CodeInput}

The producer compares the files for repeat purchases. A recipient interested
in order can open the single-interval file in another session and ask how
many accounts made a purchase after a cancellation.

\Needspace{12\baselineskip}
\begin{CodeInput}
query <- list(repeat90 = temporal_query(rep("purchase", 2), c(0, 90)))
comparison <- compare_anon(releases, query)
comparison[c("release", "achieved_support", "lower", "upper")]

path <- tempfile(fileext = ".rds")
saveRDS(releases$one_cell, path)
received <- readRDS(path)
order <- temporal_query(c("cancellation", "purchase"), c(0, 300))
analyse_anon(received, list(after_cancel = order))$answers
\end{CodeInput}

The thirty-day file determines the repeat-purchase fraction at 75\% and has
minimum audited support of ten. The single-interval file raises support to
twenty and gives \([0,75]\%\) for the same fraction. The first file supports
the claim about day~90. For the order question, the coarser file suffices
to determine that 50\% of the same forty accounts made a purchase after a
cancellation.

\section{Discussion}

What a file needs to retain depends on the analysis. A count can settle a
fixed threshold, order can settle a sequence question, and time bands can
support windows aligned with their boundaries. The grouping comparisons
also show why each question needs its own check. Narrower overlap bounds
can still span the cutoff on which an analyst's conclusion depends.

Protection depends on the facts a matcher can use. Counts and extrema
can narrow candidate sets, and global audit limits can hide differences
between individual sets. When recipients can combine releases, they can
intersect candidates obtained from different files \citep{he2011,dong2023}.
A producer therefore needs to consider the audience, other available
information and intended analyses together.

\paragraph{Use of generative AI.}
OpenAI Codex assisted with software development, validation scripts
and preparation of the manuscript. The authors are responsible for
checking the software, results and text and for the submitted version.

\section*{Data and code availability}

The Online Retail workbook is available from the UCI Machine Learning
Repository \citep{chen2015}. The follow-up measurements are distributed
as \code{pbcseq} in \pkg{survival} 3.8-6. The Charades study uses action
annotations available from the dataset authors \citep{sigurdsson2016charades}.
The ancillary replication archive contains code, aggregate results and
\pkg{longanon} 0.29.10 for the worked R example and the study replays.
The archived results retain the original study outputs. The derivations,
protocols and replay instructions are in
Appendices~\ref{sec:contracts}--\ref{supp:main-replay}.

\noindent\textbf{Acknowledgments.} We thank Stephan A. Fahrenkrog-Petersen
and Han van der Aa for publishing the PRETSA code used in our optional
adapter \citep{pretsa2023}.

\setlength{\bibsep}{.5em}
\bibliographystyle{plainnat}
\bibliography{references}

\clearpage
\appendix
\section{Audit conditions}
\label{sec:contracts}

The source roster $U$ contains all $N$ units. In the retail study each
unit's first recorded event sets its time zero. The producer checks the
roster and clock, verifies that published ranges contain the relevant
source values and confirms that all promised events were kept. These
checks connect statements about the file to the original histories.
The audit separately recomputes candidate counts from the saved file
under the declared knowledge model.

For paired intervals, the signature consists of the published endpoints,
durations, support fields and counts. The alias and sensitive category
$S_i$ are excluded. Identical signatures form classes $G$. The audit checks
\[
  |G|\geq k,\qquad
  \max_s \frac{|\{i\in G:S_i=s\}|}{|G|}\leq C.
\]
A predicate on the signature selects whole classes. A nonempty union meets
the size floor. Its category shares are size-weighted averages of the class
shares and meet the same ceiling. This argument also shows why retaining
the units and categories while merging signatures preserves these two
properties. At $C=1$ the category share is unrestricted.

For timed events, the audit checks one or two known activity and time
pairs in order. A known time picks out at most one cell of its activity
because those cells are disjoint. The cell endpoints are nondecreasing
within a history. To extend the ordered known points to a complete
history, place each unassigned event at its lower endpoint or the
most recent assigned time, whichever is later. The resulting sequence
is nondecreasing. Counting histories with the ordered cell labels
therefore gives the candidate set for these facts \citep{rafiei2020}.
The audit flags an empty census.
If the matcher also knows an exact retained invoice count $n$, the
candidate set for known points $q$ shrinks to
$\mathcal C(q)\cap\{j:n_j=n\}$, where $n_j$ is the published count.
With correct facts and source containment this intersection retains the
true target. Additional attributes, known absence and joint publication
change the matching problem \citep{he2011,dong2023}.

\section{Bounds from the saved release}
\label{supp:methods}

\subsection{Event queries}
\label{supp:event-reader}

The lower check counts a unit when one retained sequence meets the
query throughout its allowed times. The upper check asks whether
some assignment of the times is possible. If a selected event can
lie in $I$ and the next event can lie in $J$, a gap in $[a,b]$ restricts the next event to
$J\cap(I+[a,b])$. Both intervals are restricted to the query window.
The union over preceding positions propagates possible times. When context
is suppressed, the upper check projects onto the queried labels whose
occurrences were all retained. It adds the gap ranges across skipped
positions. Every source match projects to a possible match in this check.
If no queried label is fully retained, the upper indicator is one.
Averaging both indicators over $U$ bounds the recorded source fraction.

\path{tools/verify-event-enclosures.R} reproduces the three-event example.
It checks the reader's \([0,1]\) enclosure against the exact answer of one
for a release whose cell endpoints are exactly representable. The
enumeration in Section~\ref{supp:decision-design} shows how often this
distinction matters in the short-history checks.

Outward rounding preserves containment in numerical calculations.
For example, $I=[1,1+2^{-52})$ and
$J=[2,2+2^{-51})$ admit $(1,2)$ at gap one. Rounding the upper end of
$I+1$ to nearest would give two and make the intersection empty.
Version 0.29.6 rounds lower endpoints down and upper endpoints up,
using FastTwoSum to detect the sign of finite rounding errors
\citep{ogita2005}. Possible times and projected gap bounds are rounded
outwards. A lower certificate requires inclusion of the entire
outward-rounded range.

\subsection{Paired intervals and recurrence}

For an interval of unit $i$ with endpoint boxes $[s_j^-,s_j^+]$ and
$[e_j^-,e_j^+]$, the inner interval is $[s_j^+,e_j^-]$ when it is
nonempty. The outer interval is $[s_j^-,e_j^+]$. For each label $a$,
let $L_{ia}$ and $H_{ia}$ be the unions of its inner and outer intervals.
For a label set $F$, a question window $W$ and elapsed duration
$\lambda$, the total overlap $D_i(W,F)$ satisfies
\[
 \lambda\Bigl(W\cap\bigcap_{a\in F}L_{ia}\Bigr)
 \le D_i(W,F)\le
 \lambda\Bigl(W\cap\bigcap_{a\in F}H_{ia}\Bigr).
\]
The unions count simultaneous records of the same label once. In a
wave with published span $[A,B]$ and overlap envelope $[\ell,u]$,
write $v=\lambda(W\cap[A,B])$ and $o=B-A-v$. At most $o$ of the
overlap can fall outside and at most $v$ inside, so a second enclosure
for overlap in $W$ is $[\max(0,\ell-o),\min(u,v)]$. The reader intersects
the two bounds. For ordered disjoint waves, summing the intersected
bounds gives total overlap bounds. Taking their minima gives
minimum-wave overlap bounds for the specified waves. If $[\ell_i,u_i]$
bounds the resulting statistic $D_i$, then
\[
 \frac1N\sum_{i\in U}\mathbf1\{\ell_i\ge c\}
 \le \frac1N\sum_{i\in U}\mathbf1\{D_i\ge c\}
 \le \frac1N\sum_{i\in U}\mathbf1\{u_i\ge c\}.
\]
This argument uses monotonicity and containment. Further joint endpoint
constraints could tighten the enclosures. A missing endpoint fails
the corresponding recorded predicate. Endpoint means condition on the
reported eligible units. The optional synopsis retains only durations and
spans, so distinct endpoint configurations may give it the same values.

\subsection{Numerical and measurement releases}

On a common time grid, replacing complete curves by their group means
preserves the overall mean curve when every group member contributes once.
It also preserves linear summaries of that mean curve.
Dispersion and threshold counts can change. The package can group on
levels, adjacent slopes or an external MDAV result \citep{nin2006,templ2015}.
Irregular histories retain their time coordinates. Task-specific sets can
publish the number $m$ of eligible units and their attained minimum
$\ell$ and maximum $u$. With $\ell<u$ there are at least two eligible
units, and the mean lies in
\[
  [\,\ell+(u-\ell)/m,\ u-(u-\ell)/m\,].
\]
Each endpoint follows by assigning all but the two extrema to the
appropriate extreme. Equal extrema determine the mean. The reader
weights block bounds by eligible counts. For a cutoff $t$, a block with
$\ell\ge t$ contributes all $m$ units, a block with $u<t$ contributes zero,
and any other block contributes between one and $m-1$. The extrema alone
make these limits attainable. Other saved fields can tighten them.
A block without eligible units contributes neither a count nor a sum.

\section{Retail construction and matching probes}
\label{sec:knowledge-results}

From UCI Online Retail we include identified accounts whose first
supported invoice occurs in December 2010 and follow them for elapsed
$[0,300)$ days \citep{chen2015}. An event is the earliest posting per
account and invoice. Numeric codes identify purchases and C-prefixed
codes identify cancellations. Calendar times and source ordering
define the clock and ties. The projection has 8,061 events on 948
accounts, including 163 single-invoice accounts. Invoice amounts,
products and countries stay outside the release.

We cross requested $k=5,10$ with four candidates (joint-grid, adaptive
label, event-time MDAV and fixed thirty-day partitions), with $L=2,C=1$
and both labels fully retained. The adaptive and joint grids start with
daily boundaries. The verified joint grids attain minimum support five
and ten. The fixed thirty-day file is identical under both requests and
attains 15. The adaptive label and event-time MDAV candidates encounter
preservation conflicts in these configurations. An independent census
checks every singleton and pair, and source correspondence checks
containment, retention and the unit-level bounds. The eight questions
are fixed before computing their source answers and withheld from
construction.

\begin{table}[!htbp]\centering\small\setlength{\tabcolsep}{3pt}
\begin{tabular}{lrrr}\toprule Question & Source (\%) & Fixed 30d & Joint grid $k=5$\\\midrule
Repeat by 90d & 56.01 & [56.01, 56.01] & [56.01, 56.01]\\
Activity in days 180--270 & 57.59 & [57.59, 57.59] & [52.95, 60.23]\\
Three-purchase bursts & 20.78 & [0.00, 36.08] & [9.92, 31.43]\\
Purchase after cancellation & 45.46 & [45.46, 45.46] & [45.46, 45.46]\\
Repeat by 30d & 32.59 & [32.59, 32.59] & [26.05, 34.70]\\
Activity in days 90--180 & 60.44 & [60.44, 60.44] & [58.86, 61.60]\\
Cancellation gap $\leq30$d & 43.78 & [39.45, 45.57] & [37.34, 44.62]\\
Three purchases by 90d & 36.50 & [36.50, 36.50] & [36.50, 36.50]\\
\bottomrule\end{tabular}
\caption{All eight questions on the full 948-account roster. Endpoints are percentages. The first four rows form the initial workload and the last four extend it. Bounds concern the recorded cohort.}\label{tab:retail-workload}\end{table}

We combine observations from the beginning of a history or spread
through it with lengths 1, 2, 4 and 8 and with no count, a band or an exact
count. The three releases give 72 scenarios. Private correspondence
verifies that each probe retains its true target. With two spread
events the exact count adds 90, 58 and 46 unique matches among 785
accounts in the adapted $k=5$, adapted $k=10$ and fixed thirty-day files.
With eight spread events, 341 accounts qualify. The respective rates
with exact counts are then 97.65\%, 86.22\% and 83.58\%. These
frequencies apply to the specified supplied facts. The recorded results
and the raw-data replay report all scenarios and exclusions.

\subsection{PC4PM comparison}
\label{sec:external-protocol}

We use the original \pkg{p\_tlkc\_privacy} 0.0.14 and \pkg{PM4Py} 1.2.10
from PC4PM revision \code{793d28d} \citep{pc4pm2021,rafiei2020}.
The XES input records elapsed time from the original first invoice.
We use relative-time knowledge at day accuracy, $L=2$, $C=1$,
the 0.25 frequency threshold and $K=5,10$. Day preprocessing excludes
246 accounts with consecutive events of the same type on the same
day. The export retains 647 accounts and 791 events at $K=5$, and 640
accounts and 748 events at $K=10$.

The probe looks for two ordered events at their source elapsed days.
For the interval release it checks containment. For the PC4PM export
it checks equality on the exported day. In the thirty-day file all
785 targets fit, with zero unique matches, and all fit with the added
count, with 46 unique matches. In the $K=10$ export, six targets fit
without the count and five fit with it. Each probe identifies one unique
true match. Suppression and changed timestamps can both make a target
fail to fit. The native protection models apply on each file's own clock.
The replication archive reports source and exported fractions for all
eight questions and both $K$ values.

\begin{table}[!htbp]\centering\small
\begin{tabular}{lrrrrrr}\toprule
 & & & \multicolumn{2}{c}{Two timed events} & \multicolumn{2}{c}{Events and exact count} \\
\cmidrule(lr){4-5}\cmidrule(lr){6-7}
File & Accounts & Events & Target fits & Unique & Target fits & Unique \\ \midrule
Thirty-day longanon & 948 & 8061 & 785 & 0 & 785 & 46 \\
PC4PM (\(K=5\)) & 647 & 791 & 4 & 2 & 3 & 1 \\
PC4PM (\(K=10\)) & 640 & 748 & 6 & 1 & 5 & 1 \\
\bottomrule
\end{tabular}
\caption{Matching probes on the same 785 accounts. The Unique columns count cases where the target's own history fits and is the only compatible history under the common source-clock probe}
\label{tab:retail-external}
\end{table}

\section{Paired comparisons of releases}
\label{supp:design}

\subsection{Overlap and lag features at fixed release format}

Each wave has one interval for each label. Wave spans are ordered and
disjoint. Strata fix label counts. For a nonempty label subset $F$ the
within-wave overlap is
$D_{iwF}=\max(0,\min_{a\in F}e_{iwa}-\max_{a\in F}s_{iwa})$.
The full release has outward endpoint boxes, duration ranges by subset
and enclosing spans. Both arms use recurrence strata, the same exact
class handling, range-based grouping, category repair, $k=5$, $C=.8$
and rounding width .1.

Each feature is divided by its within-stratum standard deviation, with
a divisor of one for a constant feature. Feature families obtain equal
total weight divided across their coordinates. If $z_{ij}$ is standardised
feature $j$, the loss for a candidate group $G$ is
\[
  |G|\sum_j w_j\left(\max_{i\in G}z_{ij}-\min_{i\in G}z_{ij}\right).
\]
The endpoint arm uses starts and ends. The temporal arm adds overlap and
labelled endpoint lags within and between waves, which changes the
weight assigned to endpoint coordinates. Construction retains exact classes
when feasible, then anchors at the farthest remaining unit and grows
groups by incremental loss while leaving a feasible final group.
Category repair merges groups by the same loss. The twenty evaluation
questions are held out of both constructions.

The first comparison used seeds 710001--710004 and 720001--720004 for
the continuous and regime laws. Both laws had been examined before the
endpoint comparison. The replication applies the same arms and queries
to 16 additional cohorts per law, using seeds 810001--810016 and
820001--820016. All cohorts contain 960 units. The archived protocol
fixes the new seeds and summaries before the repeat.

\paragraph{Source models.}
Both laws generate independent units with dependent records within each unit.
Let $g(x)=(1+e^{-x})^{-1}$, draw a unit effect
$b_i\sim N(0,.65^2)$, and draw sensitive category
$S_i\sim\operatorname{Bernoulli}\{g(.8b_i)\}$. Set $z_{i0}\sim N(0,1)$.
The innovations denoted by $\epsilon$ are independent standard normals,
and $U_{iw}$ are independent uniform draws on $[0,1]$. The draws for
initial states and transition decisions are independent of these
innovations. Every wave records labels $A,B,C$, with
$e_{iwa}=s_{iwa}+d_{iwa}$. The notation distinguishes paired start/end records
from the gaps between separate point measurements.

For the continuous law, every unit has $M_i=2$ waves and
\[
 z_{iw}=.65z_{i,w-1}+\sqrt{1-.65^2}\epsilon_{iw},\qquad
 a_{iw}=10(w-1)+1+.8U_{iw}.
\]
The starts and durations are
\begin{align*}
 s_{iwA}&=a_{iw},\\
 s_{iwB}&=a_{iw}+2.3g(-.7+.3z_{iw}+.2\epsilon_{iwB}^{s}),\\
 s_{iwC}&=a_{iw}+2.7g(-.6-.4z_{iw}+.4\epsilon_{iwC}^{s}),\\
 d_{iwa}&=.5+4g(.35+b_i+.85z_{iw}+.5\epsilon_{iwa}^{d}).
\end{align*}
The shared effects create recurrence dependence while the starts remain
asynchronous. Bounded logistic transforms and the wave spacing keep the wave
spans disjoint.

For the regime law, labelled \code{switch} in the recorded files,
$M_i=2+B_i$ with $B_i\sim\operatorname{Bernoulli}\{g(-.8+.6b_i)\}$.
A state $h_{i0}$ is uniform on $\{-1,1\}$; at each wave it is retained with
probability .8 and otherwise reversed. Draw $\phi_i\sim U(0,2\pi)$ and
$u_i\sim U(0,1)$. Then
\begin{align*}
 z_{iw}&=.4z_{i,w-1}+\sqrt{1-.4^2}\epsilon_{iw},\\
 a_{iw}&=10(w-1)+.8+.4u_i+.4U_{iw},\\
 s_{iwA}&=a_{iw}+1+.3\sin(\phi_i+.5w),\\
 s_{iwB}&=a_{iw}+.15+1.9g(1.1h_{iw}+.4\epsilon_{iwB}^{s}),\\
 s_{iwC}&=a_{iw}+.15+1.9g(-1.1h_{iw}+.4\epsilon_{iwC}^{s}),\\
 d_{iwa}&=.6+3.8g(.3+.8h_{iw}+.65b_i+.6z_{iw}+.6\epsilon_{iwa}^{d}).
\end{align*}
This law adds persistent changes in order, unit-specific phase and recurrence
counts related to the unit effect. Both laws specify artificial short
histories with independently generated units and dependent observations
within a unit. The archived generator also fixes the random-number
call order.

\begin{longtable}{rlp{.49\textwidth}rr}\toprule No. & Role & Recorded statistic & Window & Threshold\\\midrule\endhead
1 & Primary & AB total overlap & [0, 30] & 3\\
2 & Primary & AB total overlap & [0, 30] & 4.5\\
3 & Primary & ABC total overlap & [0, 30] & 2\\
4 & Primary & ABC total overlap & [0, 30] & 3.5\\
5 & Primary & ABC minimum, waves 1/2 & [0, 30] & 1.25\\
6 & Primary & ABC minimum, waves 1/2 & [0, 30] & 2\\
7 & Primary & AB total overlap & [0, 10] & 1.75\\
8 & Primary & AC total overlap & [10, 20] & 1.75\\
9 & Primary & ABC total overlap & [3, 16] & 2\\
10 & Primary & AB total overlap & [2, 18] & 3.5\\
11 & Control & A start (wave 1) & -- & 1.4\\
12 & Control & B end (wave 2) & -- & 15.5\\
13 & Control & A start (wave 2) minus A start (wave 1) & -- & 10\\
14 & Control & C start (wave 1) minus B start (wave 1) & -- & 0\\
15 & Secondary & BC total overlap & [10, 30] & 2.6\\
16 & Secondary & AC total overlap & [4, 15] & 1.3\\
17 & Secondary & ABC minimum, waves 1/2 & [0, 30] & 1.65\\
18 & Secondary & C end (wave 1) & -- & 4.8\\
19 & Secondary & B end (wave 2) minus B end (wave 1) & -- & 10.2\\
20 & Secondary & C start (wave 2) minus A start (wave 2) & -- & 0.6\\
\bottomrule\caption{All twenty fixed questions. A dash in the window column denotes an endpoint or lag condition. Thresholds and windows use artificial model-time units.}\label{tab:questions}\end{longtable}

For each cohort, average endpoint-minus-temporal width differences
over the ten primary queries to obtain $\Delta_b$. We estimate the
mean gain separately for the first study ($B=4$) and the repeat
($B=16$) under each law using $\bar\Delta\pm
t_{B-1,.975}s_\Delta/\sqrt B$. Exact calibration requires normal
cohort contrasts. The repeat yields 16 positive gains in 16 cohorts
for each law. A binomial interval for the probability of a positive
gain is $[0.794,1]$ under each fixed law.

The recorded fraction with three or more units of AB overlap in $[0,30]$
exceeds 50\%, 55\% and 60\% in every new cohort. For those cutoffs,
temporal grouping certifies exceedance in 11, 1 and 0 continuous cohorts
out of 16. Endpoint grouping certifies none. Under regime timing the
counts are 16, 15 and 12 with temporal grouping and 15, 10 and 2 with
endpoint grouping. All other assessments remain open.

For each file we count all units sharing a signature and calculate the
largest confidential category share within that class. The archive
records how many units have each pair of values in every cohort.
Matching the simulated units privately across the two files gives the
direction of the changes. Under the regime law, 14.7\% have fewer
candidates and 14.0\% have more, averaged over cohorts. The largest
share rises for 25.8\% and falls for 25.8\%. The main audit treats
each file on its own. The saved profiles include the full distributions
and all twenty query answers, obtained by a separate reader process.

\subsection{Overlap decisions and feature families}
\label{supp:decision-design}

We draw 200 units for each of four seeds at every combination of timing
law and incidence (45, 54, 55, 56 and 70\%). The original generator
supplies the timestamps and category. For a randomly designated
fraction of units, B starts within 0.03--0.24 units after A in each wave,
and both durations are at least 2.2. The other B records start at 7.5
within each wave and last at most 1.5. A retains its start and has
duration at least 2.2. C and the recurrence counts retain their source
laws. These rules control exceedance of three total units of AB overlap.
The lower bound must exceed 55\% to establish that the source fraction
exceeds it. An upper bound at or below 55\% rules out exceedance. The
two main arms have the same decision counts at each tested incidence.
Both leave all eight cohorts open at 56\%.

All seven arms use the same range heuristic and output fields. Each
nontrivial feature subset has two weighting schemes, one giving equal
total weight to families and the other giving equal weight to each
standardised coordinate. The endpoint-only arm gives the same weight
to each coordinate under either scheme. With equal family weights, adding
overlap alone narrows mean bounds by 5.73 and 4.46 points under continuous
and regime timing. Adding lag alone widens them by 1.31 and 0.35 points.
Adding overlap and lag together narrows the bounds by 3.89 and 2.49 points.
With equal coordinate weights,
the mean gains from adding overlap alone are 6.35 and 4.65 points for
the continuous and regime laws. Adding both families gives gains of
3.26 and 3.11 points. Under caps of 0, 10 and 20\% on the fraction
losing candidates, the width-based choice between the published
full temporal and endpoint variants selects temporal grouping in
1, 6 and 24 of 40 cohorts. The mean gains across all 40 are 0.06,
0.47 and 2.24 points. With no cap, 33 switch and the mean gain is 3.57.

\paragraph{Recorded activity intervals.}
The Charades videos were enacted and annotated for an activity-recognition
study \citep{sigurdsson2016charades}. We use the official train and test
annotation files as a single descriptive collection. The most frequent
pair of labels when requiring at least two eligible clips per person is
\texttt{c106} and \texttt{c107}. Eligibility requires positive annotated
durations inside the reported clip length, up to 60 seconds. We select
the earliest annotation for each label in the first two eligible clips
by video identifier. The two clips occupy disjoint 60-second slots.
Their order and spacing are bookkeeping. The outcome uses the annotated
durations within each clip. For overlap of at least two seconds in
each clip, the true fraction is 85.92\%, with bounds $[42.25,100]\%$ for
endpoints and $[49.30,100]\%$ for temporal grouping. Temporal grouping
reduces candidates for five of the 71 units. The raw annotations are
available from the original source under its data licence.

\paragraph{Exact check on short event histories.}
For nondecreasing cell indices with half-open cells $[a_i,b_i)$,
a qualifying pair with gap at most one exists whenever some adjacent
pair has $a_{i+1}-b_i<1$. A history can fail the query if every adjacent
gap is greater than one. Starting at the first cell's lower endpoint,
compute $g_1=a_1$ and $g_i=\max(a_i,g_{i-1}+1)$. These are the infima
under that constraint. If each $g_i<b_i$, sufficiently small
positive perturbations realise the strict gaps while staying in the
cells. The reader is conservative in four of 60 configurations across
widths 0.5, 1 and 2. The exact bounds leave 20 open because of the
coarsened times. The other 36 are resolved by both methods. The
archive supplies the fixtures and recorded outputs.

\subsection{Same MDAV groups, different published fields}
\label{supp:pbc}

Using \code{survival::pbcseq} 3.8-6, take each eligible participant's
mean log-base-two bilirubin in $[365,1095)$ minus that in $[0,365)$
days from enrolment. A doubling corresponds to a change of at least one.
Among 312 participants, 249 have readings in both windows. The declared
reading range $[-4,6]$ clips no reading and gives a possible change in
$[L,U]=[-10,10]$. Within the two eligibility strata, \pkg{sdcMicro} 5.8.2
groups the two window means, counts and summaries of albumin, oedema and
ascites. Identical centroid vectors define the groups reused in the
sets with 30-day cells. Both releases have group sizes from eight to
fifteen and maximum treatment share .875.

For an eligible group of size $m$, if $r$ changes are at least $t$ and
the group mean is $d$, the necessary inequalities are
\[
    rt+(m-r)L \;\leq\; md\;\leq\; rU+(m-r)t.
\]
For $L<t\leq U$ the reader bounds the possible integer count
with these weak inequalities and a numerical tolerance. Values just
below $t$ can approach the upper limit. For $t\leq L$ every value
qualifies and for $t>U$ none qualifies. For the matched-set file the
count follows from the attained extrema as in the preceding section.
The comparison of exact published values uses a tolerance of \(10^{-12}\)
when checking whether a recorded change equals a released extremum or
centroid change.

A single count gives 43 doublings. A histogram on fixed log-change
bands gives exact answers at band boundaries and bounds at interior
cutoffs by assigning the within-band count across the cutoff. The
two archived histograms use integer or half-integer internal boundaries.
The smallest occupied counts are four and one respectively. Both
histograms give narrower bounds than the matched sets at the five
examined cutoffs. A comparison of disclosure would require a common
model for histograms and grouped releases. The archive reports the
cutoffs, timing windows and native Hellinger comparison.

\subsection{Regular and irregular simulation settings}

Each scenario has six independent 128-unit cohorts and uses one episode
of horizon one, coupling .5, noise .15 and trend .3. The generator uses
Gaussian node transitions with the exact Ornstein--Uhlenbeck transition
rule and linear interpolation between nodes. Regular cases use 24 common
times. Their triples for memory, regime displacement and motif
probability are \((.05,0,0)\), \((.25,.4,.05)\) and \((.6,1.2,.2)\).
Only the first channel enters the curve release. Irregular cases use 32
latent nodes and the middle triple. The input retains both channels,
timestamps, repetitions and observation statuses. The settings below
vary several aspects of visiting together.

\begin{table}[!htbp]\centering\small
\begin{tabular}{lrrrrrrr}\toprule
Schedule & Rate & State coeff. & Dropout & Missing & Repeats & Shared clock & Empty units \\\midrule
Independent & 18 & 0 & 0 & 0 & 0 & 0 & 0 \\
Informative & 10 & .8 & .15 & .08 & .1 & .3 & .05 \\
Sparse & 5 & 1.6 & .3 & .15 & .2 & .5 & .1 \\\bottomrule
\end{tabular}
\caption{Baseline visit rate, latent-state intensity coefficient, dropout hazard and remaining observation probabilities}
\end{table}

For scenario \(s=1,2,3\) and replicate \(b=1,\ldots,6\), seeds are
\(910000+100s+b\) for regular and \(920000+100s+b\) for irregular
cohorts. The seed for construction \(j\) adds \(930000+10k+j\) to
the source seed. Each source uses \(k=4,8\). The irregular comparisons
use the same measurement-set format and category repair with \(C=1\),
time width .1, value width .25 and feature window \([0,1]\). The mean
and slope tasks work from recorded values and the changes compare
\([0,.5)\) with \([.5,1.01)\). The paired intervals use six source
cohorts and five degrees of freedom. They are marginal intervals.
The archive contains the per-source results for both group sizes. The
original numerical simulations used \pkg{longanon} 0.25.1. The replay
with 0.29.10 uses joint history sets for irregular measurements. The
run log records the changed release and matching-model labels and the
number of saved records. The achieved support, 756 analysis rows,
source diagnostics and independent reader checks agree with the
archived study outputs.

\subsection{Mechanism-error bands for fixed counts}
Each retail query set of size \(Q\) allocates \(1/Q\) of its budget per
integer-Laplace count. The separate budget is \(\epsilon=1\) per set,
and the joint bound for releasing both sets of noisy answers is
\(\epsilon=2\). Let \(b_j\) be the verified backend noise scale, rounded
up from \(Q\). A common tail bound with an integer guard gives
the component radii \([b_j\log(2Q/.05)+1]/N\). The union bound
covers all \(Q\) counts at the stated level under the noise mechanism.
Widths are reported before clipping to \([0,1]\) at \(N=948\).
The archived tables record the released estimates, error radii and
clipped intervals.

\section{Replication}
\label{supp:main-replay}

Unpack \path{longanon-replication.zip} from the preprint record and install
the included \pkg{longanon} 0.29.10. This version runs the worked example
in \path{examples/event-release.R} and the study replays below. The
empirical replay also uses \pkg{survival} 3.8-6 and \pkg{sdcMicro} 5.8.2.

Obtain \code{Online Retail.xlsx} from UCI \citep{chen2015} and make
pandas and openpyxl available to \code{python3}. From the replication
archive, run the following with a new output directory.
\begin{verbatim}
Rscript --vanilla tools/reproduce-main-results.R \
  "Online Retail.xlsx" NEW_SOURCE_OUTPUT
\end{verbatim}
The command verifies the eight retail questions, the additional cutoff,
the 72 matching scenarios and the follow-up release profiles and
histograms. The optional PC4PM replay takes the Python executable from
the environment documented in \path{validation/retail-software-comparison/README.md}.
The UCI and Charades source files are obtained separately from their
publishers.

The installed \path{case-studies/temporal-feature-value/reproduce.R}
recipe regenerates the first eight overlap cohorts in \code{confirm}
mode. For the 32 additional cohorts, run the following. The last argument
to the first script sets the number of workers.
\begin{verbatim}
Rscript --vanilla studies/temporal-replication/run.R NEW_COHORTS 1
Rscript --vanilla studies/temporal-replication/summarise.R NEW_COHORTS
\end{verbatim}
The interval decision experiments and the Charades comparison have
additional commands in \path{studies/decision-design/README.md}.
Run \path{tools/contribution-numeric-study.R} with \code{--output} and a
new directory for the regular and irregular trajectory simulations.
The aggregate tables in the archive record the simulation and
application outputs compared in the paper.

\end{document}